# Ultrafast Anisotropic Optical Nonlinearity Enabled by a Strongly Coupled Dielectric Metasurface

Yingying Zhang, Jinhai Si, Xun Hou, Kuidong Wang*

*Key Laboratory for Physical Electronics and Devices of the Ministry of Education and Shaanxi Key Lab of Information Photonic Technique, School of Electronic Science and Engineering, Xi’an Jiaotong University, Xi’an, 710049, China*

Email: wangkuidong@xjtu.edu.cn

## Abstract

Transient anisotropic optical nonlinearity plays a critical role in achieving polarization-related high-speed nonlinear photonic devices. However, current ultrafast anisotropic nonlinear optical strategies exhibit either strong nonlinear anisotropy, or large optical nonlinearity with limited anisotropy, or ultrafast nonlinear responses, simultaneously realizing these characteristics within a single platform is still challenging. Here, by taking advantages of anisotropic strong coupling between quasi-bound states in the continuum of high-index dielectric nanostructures and epsilon-near-zero mode of an indium tin oxide film, we achieve an order-of-magnitude enhancement in both second- and third-harmonic generation (SHG and THG), along with strong nonlinear anisotropy factors of 25 for SHG and 6 for THG, respectively. Such a large nonlinear anisotropy can also be observed in polarization-dependent pump-probe measurements, which further shows a temporal response of 600 fs. This study not only provides an efficient way for realizing large anisotropic nonlinear optical systems with femtosecond responses, but also offers opportunity for high-speed polarization-selective nonlinear nanophotonic devices.

# Introduction

Time-varying anisotropic optical nonlinearity plays a key role in modern active nonlinear photonic devices with polarization functions. It sets a fundamental basis for active polarization optics, dynamic optical modulators, and polarization-sensitive microscopic techniques[1-3]. The nonlinear optical anisotropy of a material strongly depends on the polarization direction of the illuminated light, and usually holds the largest nonlinear contrast ratio at specific orthogonal polarization directions. Considerable efforts have been devoted to engineering such active anisotropic nonlinearity in low-dimensional semiconductors, whose symmetry-dependent nonlinear susceptibilities give rise to strong anisotropic nonlinear responses[4-9]. Meanwhile, organic molecular crystals and organic-inorganic hybrid materials also offer opportunities for strong and highly anisotropic harmonic emissions by molecular alignment and crystallographic symmetry[10-12]. Apart from the intrinsic nonlinear anisotropy of materials, plasmonic[13-18] and high-index dielectric nanocavities[19-25] have also been designed especially for reducing the optical response time of polarization-dependent optical nonlinearities (picoseconds to sub-picoseconds) via resonantly enhanced and spatially tailored electromagnetic fields. However, these active nonlinear optical platforms typically exhibit either strong nonlinear anisotropy, or large optical nonlinearity with limited anisotropy, or ultrafast nonlinear responses, while simultaneously achieving all three characteristics within a single platform remains challenging.

Optical strong coupling (OSC) provides a promising route for accessing large optical nonlinearity with ultrafast responses by hybridizing the properties of different optical modes[26,27]. When a nanocavity mode interacts with an adjacent optical transition at the same resonant frequency, new hybrid modes can form when the energy exchange rate between the modes exceeds each dissipation rate. The formation of such hybrid modes can strongly enhance the local electric field, thereby boosting the transient optical nonlinear effects of the coupled system. Particularly, with the introduction of epsilon-near-zero (ENZ) mode of semiconductor nanofilms, the temporal response of the optical nonlinearity in OSC systems can be reduced to sub-picoseconds[28-32]. Especially considering the involvement of high-index dielectric metasurfaces, realizing low-loss, large optical nonlinearity with sub-picosecond optical responses becomes possible. However, most current ENZ-based dielectric OSC systems exhibit polarization-near-independent nonlinear behavior[30,31,33,34], which strongly restricts the achievement of ultrafast anisotropic large nonlinearity.

Here, by investigating a polarization-sensitive optical strongly coupled system between quasi-bound states in the continuum (q-BIC) mode of a high-index dielectric metasurface and the ENZ mode of an indium tin oxide (ITO) film, we demonstrate an efficient enhancement of harmonic generation along with a large nonlinear anisotropy simultaneously with a response time of 600 fs. The anisotropic strong coupling is achieved when a $y$-polarized q-BIC mode can be spectrally tuned with respect to the ENZ mode and shows a clear anticrossing signature with a Rabi splitting of 230 meV, whereas no coupled feature takes place in the orthogonal polarization direction. This polarization-selective hybridization enables an order-of-magnitude enhancement of both second- and third-harmonic generation (SHG and THG), accompanied by pronounced polarization anisotropy with nonlinear anisotropy factors of 25 for SHG and 6 for THG, respectively. Such a large nonlinear anisotropy can be further evidenced by polarization-dependent transient measurements, where an order-of-magnitude contrast in transmission-modulation amplitudes between orthogonal polarization channels is observed. In addition, the temporal response of the coupled system is 600 fs. These results establish a strategy for integrating large nonlinear anisotropy, strong optical nonlinearity, and ultrafast optical responses within a single platform, and further offer opportunities for high-speed polarization-multiplexed frequency converters and dynamically reconfigurable nonlinear meta-devices.

# Result and discussion

## Linear optical response of the coupled system

The optical strongly coupled metasurface is constructed by integrating the q-BIC mode of a periodic array of asymmetric amorphous silicon (a-Si) bi-rods with the ENZ mode of a 33-nm ITO film, as sketched in **FIG.1(a).** The structural anisotropy enables strong hybridization between the q-BIC resonance and the ENZ mode in the $y$-polarized direction, whereas the orthogonal polarization remains outside the strong-coupling regime. This polarization-selective hybridization gives rise to pronounced optical anisotropy, facilitating the realization of strong anisotropic nonlinear optical responses, e.g., harmonic generation. The linear permittivity of the ITO film was measured by spectroscopic ellipsometry (M-2000, J.A. Woollam Co. Inc.) and shows zero value around 1300 nm (real part), establishing the ENZ spectral region in the near-infrared range (**FIG.1(b)**). To identify the optical property of the ENZ mode, Maxwell’s equations for an air/33-nm ITO/glass multilayer system were calculated[35,36]. As shown

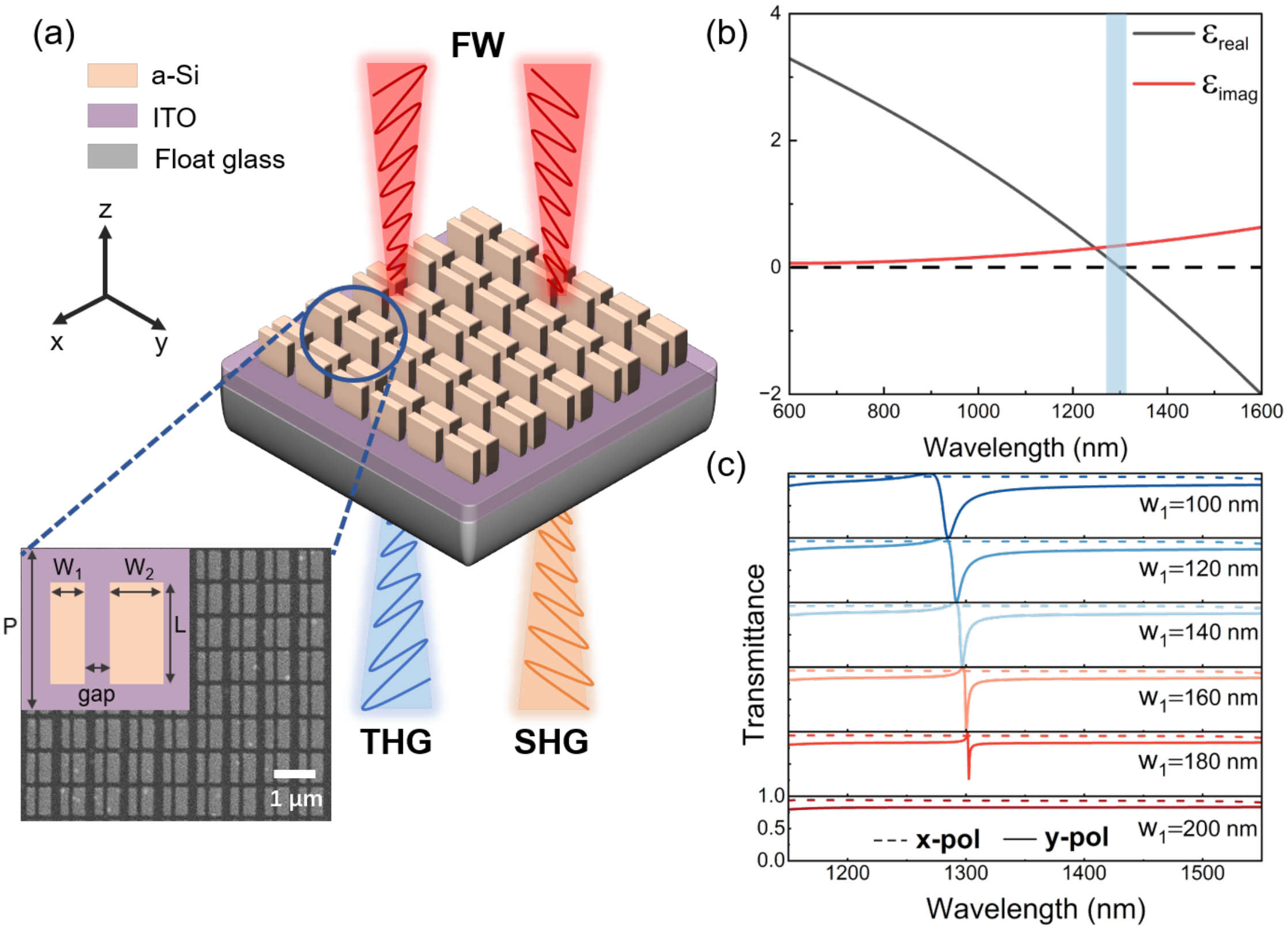

**FIG. 1** (a) Schematic of the anisotropic harmonic generation based on strong coupling metasurface and the SEM of the strong-coupling system (b) Measured real and imaginary parts of the ITO permittivity; the shaded spectral region marks the ENZ crossing near 1.3 μm. (c) Simulated transmission spectra of the double-rod structure under $x$-polarized (dashed curve) and $y$-polarized (solid curve) incidence, revealing the transition from a true BIC to a q-BIC mode induced by the structural asymmetry.

in **Figure.S1**, the dispersion of the ENZ mode is close to the ENZ frequency and remains nearly constant at a given $k_{//}$ range, meanwhile, this mode lies on the right side of the air-light line. Therefore, an adjacent nanostructure that can support a wide range of wavevector components is required to efficiently excite the ENZ mode[37]. The dispersion of the ENZ mode therefore defines the spectral region of the q-BIC mode for the requirements of strong coupling.

To bring the q-BIC resonance into a spectral overlap within the ENZ region for strong coupling, the unit cell of the metasurface is designed with a lateral period of $750 \times 750$ $nm^2$, while the length of a-Si nanorods and the gap between two rods inside the unit cell are fixed at 650 nm and 150 nm, respectively. To analyze the optical properties of the q-BIC mode, an array of unit cells was placed on top of a glass substrate, where no ITO layer exists; only the width of one of the nanorods ($w_1$) inside the unit cell is changed. When the two nanorods have identical widths ($w_1 = w_2$), the metasurface preserves in-plane symmetry while completely suppressing the radiative leakage, resulting in a vanishing radiative linewidth (**FIG.1(c)**). Under this condition, the structure supports a symmetry-protected BIC at the $\Gamma$ point of the first Brillouin zone, with a near-infinite quality (Q) factor theoretically larger than $10^6$, as indicated in **Figure.S2(a)**. To facilitate the observation of the BIC mode in the spectrum, the in-plane symmetry should be broken[38]. In our case, we introduce such an in-plane asymmetry by reducing the width of one of the nanorods inside the unit cell ($w_1 < w_2$). This leads to the transition from the ideal BIC into a radiative q-BIC characterized by an observable narrow, high-Q resonance in the transmission spectrum (**FIG.1(c)**). Multipolar decomposition indicates that the q-BIC mode originates primarily from the cooperative contributions of the magnetic dipole and electric quadrupole radiation (**Figure.S2(b)**). The numerical procedures used to calculate the linear optical response and eigenmodes of the metasurface are described in detail in the Methods. The q-BIC mode is broadened and blueshifted when further increasing the structural asymmetry, i.e., reducing $w_1$. It should be noted that the q-BIC resonance can be only excited by *y*-polarized optical illumination, whereas no mode exists in the case of *x*-polarized light irradiation for all $w_1$ values (see Supporting Information S3). This intrinsic polarization selectivity provides the basis for realizing anisotropic optical properties of q-BIC-based strong coupling.

Considering the existence of the ITO layer, the dispersion of the polarization-dependent strongly coupled system can be analyzed by changing the asymmetry of the a-Si nanorods. Under *y*-polarized light illumination, the transmission spectra reveal a clear anticrossing signature and the two coupled branches associated with the hybridization (**FIG.2(a)**). As the asymmetry decreases, i.e., $w_1$ increases, the upper coupled branch shifts progressively towards longer wavelengths, whereas the lower coupled branch shifts slightly from 1.45 to 1.5 μm (center wavelength). The dispersive behavior of upper/lower coupled resonances in this system resembles that of ENZ-

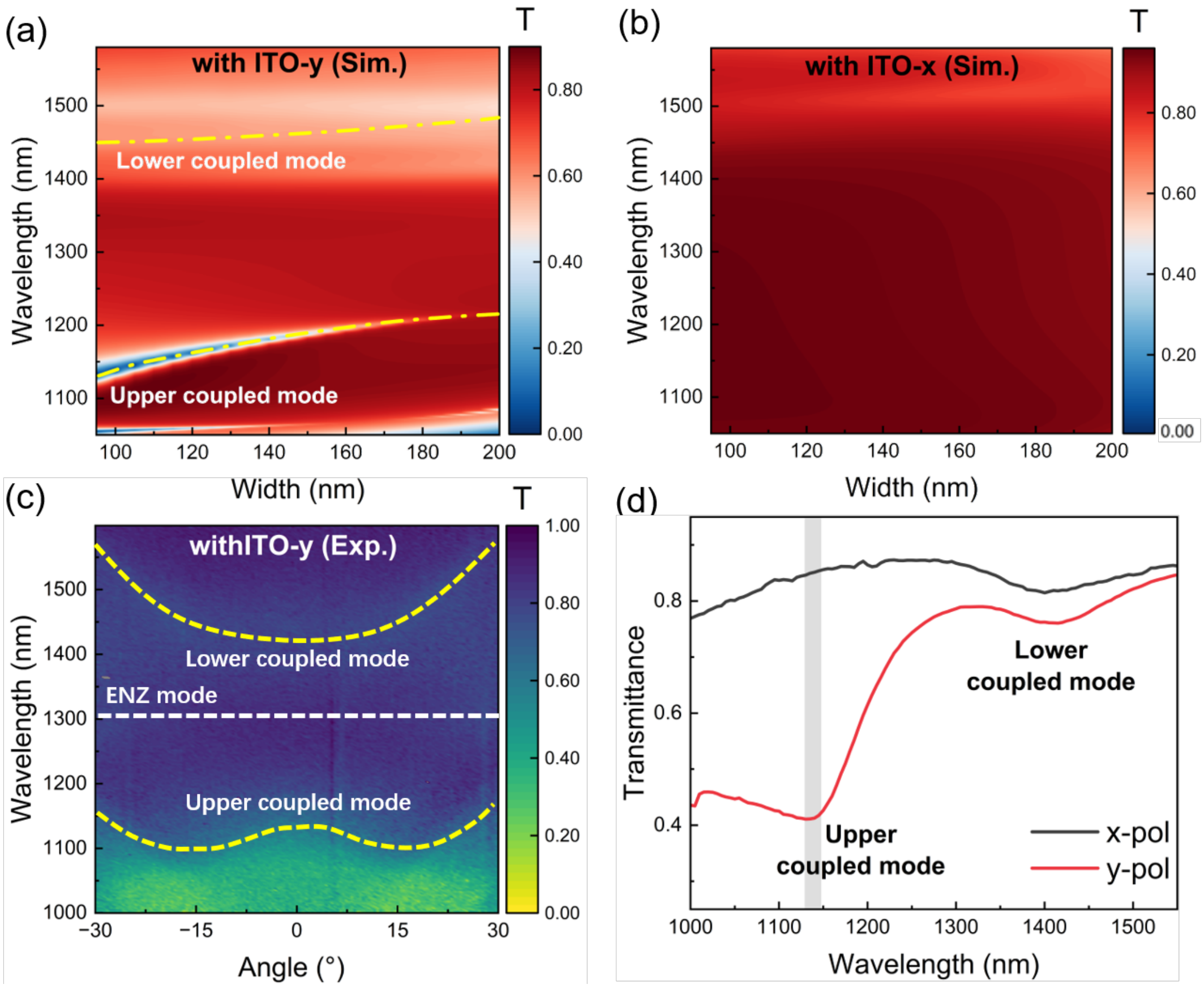

**FIG. 2** (a) Simulated transmission spectra of the strongly coupled sample under *y*-polarization. (b) Simulated transmission spectra of the strongly coupled sample under *x*-polarization. (c) Angle-resolved spectra of the strongly coupled sample ($w_1$=140 nm) under *y*-polarization. (d) Transmission spectra of the strongly coupled sample ($w_1$=140 nm) at normal incidence under *y*- and *x*-polarization.

based strongly coupled plasmons[39,40] and Mie resonances[30,31]. In contrast, under *x*-polarized optical irradiation, no coupled resonance is observed (**FIG.2(b)**), demonstrating pronounced polarization selectivity for the coupled resonances.

Such a polarization-sensitive strong coupling can be evidenced by experimental verification of a fabricated ITO-dielectric metasurface, where $w_1=140$ nm. The fabrication procedures can be found in the Methods section. The experimentally observed upper coupled mode in **FIG.2(c)** initially blueshifts towards shorter wavelengths at intermediate angles and subsequently redshifts at larger angles, whereas the lower coupled mode undergoes a relatively continuous redshift [40-42]. This suggests that the dispersion of the upper coupled mode may originate from the interaction between the momentum-dependent photonic dispersion and the angle-dependent hybridization between the q-BIC and the relatively weakly dispersive ENZ mode[43,44]. Specifically, varying the in-plane wavevector can modify both the spectral detuning and the electromagnetic-field overlap between the two modes, thereby modulating their effective coupling strength (**Figure S4(b)**). At normal incidence, the Rabi splitting of the coupled system is around 230 meV based on the analysis of the coupled oscillator model (Supporting Information S4). To directly compare the polarization-dependent optical responses at normal incidence, the transmission spectra of the hybrid metasurface under orthogonal linear polarizations are presented in **FIG.2(d)**. Under *y*-polarized excitation, two distinct hybrid resonances are observed near 1130 and 1430 nm, consistent with the normal-incidence features in the angle-resolved spectra. In contrast, no corresponding hybrid resonances are observed under *x*-polarized excitation, confirming the pronounced polarization selectivity of the strongly coupled system. Therefore, both the simulated and measured spectra show pronounced polarization-selective strong coupling between the q-BIC mode and the ENZ mode, providing the linear-optical basis for the anisotropic nonlinear optical response investigated below.

## Anisotropic nonlinear responses of the coupled system

To elucidate the role of strong coupling in governing both enhancement of nonlinear optical effects and nonlinear anisotropy, we systematically investigated the

wavelength-, polarization-, and incidence-angle-dependent SHG and THG by exciting the coupled metasurface with a tunable femtosecond laser. As shown in **FIG.3(a)** and **FIG.3(b)**, both SHG and THG exhibit pronounced wavelength-dependent intensity, with their maximum values occur when the center wavelength of the incident $y$-polarized fundamental light is located around the upper coupled mode (1130 nm). Under oblique incidence, SHG exhibits a pronounced peak under resonant excitation, whereas no detectable SHG signal is observed at normal incidence. In contrast, the THG response exhibits a pronounced peak at 1130 nm under normal incidence. This clearly indicates the role of strong coupling in both second- and third-order optical nonlinearity enhancement. These enhancement effects can be further confirmed by comparing the harmonic fields of the strongly coupled system at the coupled resonance with those of a 200-nm a-Si reference film under the same excitation condition. As presented in the inset of **FIG. 3(a)** and **FIG. 3(b)**, an order-of-magnitude enhancement in both harmonic signals is observed. This highlights the effectiveness of the coupled architecture in enhancing nonlinear optical responses across second and third orders, and suggests that resonant field localization of the coupled mode plays a central role in enhancing nonlinear frequency conversion.

When the $y$-polarized incident fundamental light is converted into $x$-polarization, i.e., no strong coupling occurs, the intensities of both SHG and THG are strongly suppressed, as indicated in **FIG.3(c)** and **FIG.3(d)**. Such an incident-polarization-dependent harmonic generation points toward the intrinsic nonlinear anisotropy of the coupled system. To quantify the nonlinear anisotropic behavior, a nonlinear anisotropy factor is defined as $A_{SH(TH)} = I_{SH(TH)-y}/I_{SH(TH)-x}$, where $I_{SH(TH)-y}$ and $I_{SH(TH)-x}$ represent the intensities of SHG and THG with $y$- and $x$-polarized incident fundamental light. At an incidence angle of 20°, $A_{SH}$ is approximately 12, whereas $A_{TH}$ is around 4 under normal incidence.

To optimize the nonlinear anisotropy factor, incident-angle-dependent $A_{SH}$ and $A_{TH}$ are also investigated as displayed in **FIG. 3(e)** and **FIG. 3(f)**; both harmonic fields exhibit substantial polarization anisotropy that can be continuously tailored by the incidence angle. This angular dependence is consistent with changes in the field

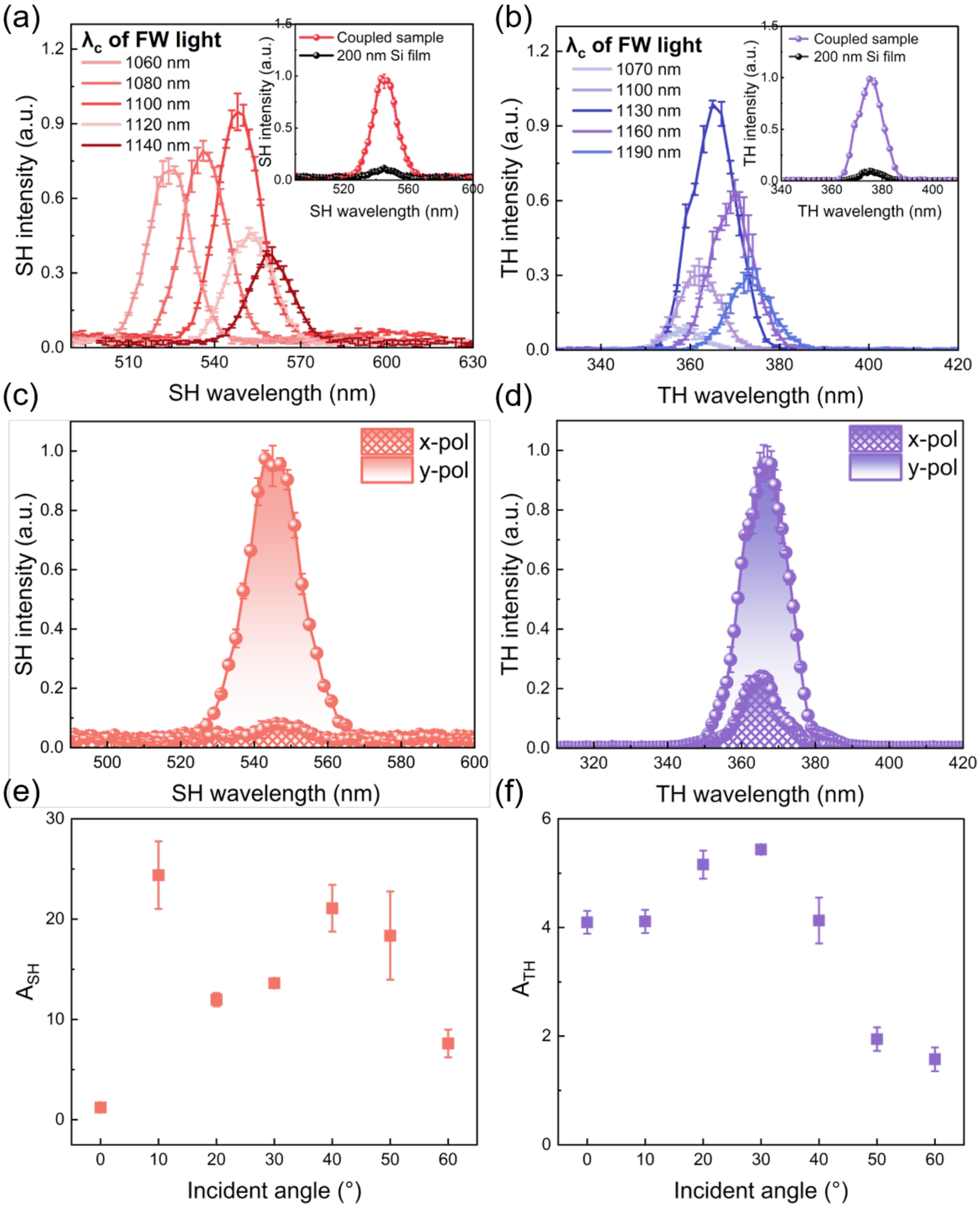

**FIG. 3** (a) Normalized SHG intensity of the strongly coupled sample versus fundamental wavelength at a 30° angle of incidence. (b) Normalized THG intensity of the strongly coupled sample versus fundamental wavelength at normal incidence. $λ_c$: center wavelength. Inset: Normalized (a) SHG and (b) THG intensities of the strongly coupled sample and 200-nm a-Si films at an incident intensity of 40 $GW/cm^2$. (c) SHG spectra under *x*- and *y*-polarized excitation at an incidence angle of 20°. (d) THG spectra under *x*- and *y*-polarized excitation at normal incidence. Incident-angle-dependent (e) SHG intensities and (f) THG intensities of the strongly coupled sample under *y*-polarization.

components and nonlinear source contributions accessed under oblique excitation[45]. $A_{SH}$ reaches a maximum of approximately 25 at an incidence angle of 10°, whereas the $A_{TH}$ holds a maximum of 6 near 30°. The distinct angular dependences of the two harmonics indicate that their polarization-selective nonlinear responses are governed by different combinations of symmetry constraints, resonant field distributions, and nonlinear polarization contributions. Collectively, these results demonstrate that strong coupling provides a versatile platform for enhancing multiple nonlinear optical processes while enabling harmonic-order-dependent control over their polarization anisotropy, offering opportunities for polarization-selective nonlinear nanophotonic devices.

The ultrafast dynamics of the anisotropic optical response were further investigated using polarization-resolved pump-probe spectroscopy. The transient transmission modulation was measured under orthogonally polarized probe excitation to characterize the polarization dependence of the optical response. As shown in **Fig.4(a)**, the details of the measurements are described in the Methods section. Here, the modulation depth of the transmitted light at a time delay $t$ is defined as $\frac{\Delta T(t)}{T_0} = (T(t) - T_0))/T_0$, with time zero defined as the maximum change in transmittance. The transmitted intensity modulation for $y$-polarized light is 1 order of magnitude larger than that for $x$-polarized light. Such an anisotropic modulation further confirms the large nonlinear anisotropy of the strongly coupled system. The transmittance recovers to its initial value with an exponential recovery time constant of approximately 600 fs, which is associated with the relaxation dynamics of photoexcited electrons in the conduction band. The temporal response of the coupled system can be described by a two-temperature model (TTM), where the ultrafast dynamics of the system can be understood in terms of laser-induced redistribution and thermalization of conduction-band electrons. Following the excitation by femtosecond optical pulses, a part of the absorbed optical energy is initially deposited into a nonthermal electron population. Electron-electron (e-e) scattering subsequently redistributes this energy and establishes a hot Fermi-Dirac distribution characterized by an elevated electron temperature ($T_e$).

The hot electrons then transfer energy to the lattice through electron-phonon (e-p) scattering, causing the lattice temperature to rise until thermal equilibrium is restored. For simplicity, the transient optical response of the hybrid structure is approximated as a linear superposition of the electronic temperature and lattice temperature contributions from the ITO and a-Si films, each independently described by two-temperature model. As shown by the calculations in **Fig.4(b)**, $T_e$ exhibits a characteristic buildup time of approximately 200 fs, followed by a decay time of ~700 fs, consistent with the sub-picosecond-to-picosecond hot-electron relaxation dynamics of the coupled sample.

Collectively, these results establish structural anisotropy as an effective and generalizable design parameter for tailoring strongly coupled systems, enabling simultaneous control over high-Q confinement, local-field enhancement, and higher-order nonlinear frequency conversion within a single planar platform. A previous study has reported strong coupling between BIC and ENZ modes[46]. This work mainly focused on combining strong coupling with the intrinsic nonlinearity of ENZ materials to enhance the third-order nonlinear response of the system. However, it lacks discussion of anisotropic nonlinearity and ultrafast response of such hybrid systems. Beyond the

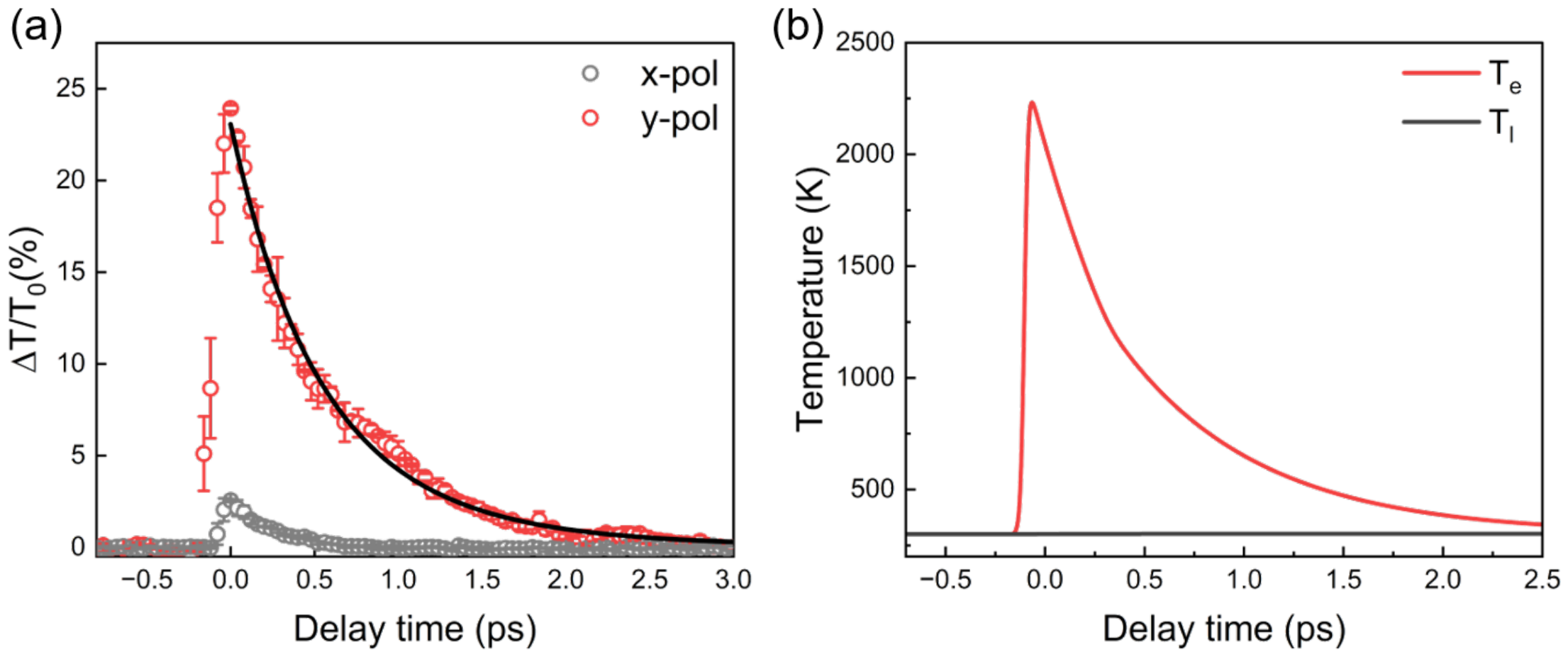

**FIG. 4** (a) Measured transient transmission modulation under *x*- and *y*-polarized probing at 1140 nm with a pump fluence of 6 mJ $cm^{-2}$. The black solid curve represents the exponential fit to the relaxation dynamics. (b) Temporal evolution of the electron temperatures of the coupled system calculated using two-temperature models. The red solid curve represents the linear superposition of the electronic temperature responses.

specific ENZ-BIC architecture demonstrated here, this strategy offers a versatile and broadly applicable route toward polarization- and angle-programmable nonlinear metasurfaces, and may be readily extended to other high-Q photonic resonances and to active or electrically tunable ENZ materials for dynamic reconfiguration. We anticipate that this work will stimulate further exploration of strongly coupled anisotropic systems for compact ultrafast optical modulators, polarization-multiplexed harmonic sources, and reconfigurable nonlinear nanophotonic devices.

# Conclusion

We experimentally demonstrate an anisotropic ENZ-BIC hybrid metasurface by integrating asymmetric silicon nanoantennas, which support high-Q quasi-BIC resonances, with an ultrathin 33-nm-thick ITO film exhibiting an epsilon-near-zero response in the near-infrared. Spectral overlap between the quasi-BIC and ENZ modes gives rise to pronounced anticrossing and strongly polarization-dependent hybrid resonances, highlighting the role of structural anisotropy in engineering their coupling. Leveraging the strong local-field confinement within the ENZ layer, the hybrid system exhibits a tenfold enhancement of THG relative to bare ITO and silicon references, together with the emergence of appreciable SHG under oblique incidence despite the centrosymmetry-forbidden response at normal incidence. Both harmonic processes display pronounced polarization selectivity and incidence-angle dependence, and the spectral coincidence between the SHG maximum and the angle-induced blueshift of the lower polariton branch provides compelling evidence that the hybrid modes govern the observed nonlinear enhancement and its anisotropy. Polarization-resolved ultrafast pump-probe measurements further reveal a pronounced contrast in transient modulation depth between $y$- and $x$-polarized probes, extending the anisotropic character of the coupled system from the frequency domain to the time domain.

# Methods

## Fabrication of the strongly coupled dielectric metasurface

The silicon bi-rods samples investigated in this work were fabricated on 33-nm-thick ITO films using a standard electron-beam lithography and reactive ion etching process. First, an approximately 200-nm-thick a-Si film was deposited onto the 33-nm ITO substrate by vacuum magnetron sputtering at a deposition rate of 19.2 nm/min using a commercial MSP-300B sputtering system. A positive-tone PMMA resist (679.04, Allresist GmbH) was subsequently spin-coated onto the a-Si film at 500 rpm for 5 s, followed by 3000 rpm for 60 s, yielding a resist thickness of approximately 300 nm. The coated sample was then baked at 150 °C for 3 min. The desired bi-rods patterns were defined by electron-beam lithography using a Sigma 300 system operated at an accelerating voltage of 25 kV. After exposure, the sample was developed in a methyl isobutyl ketone/isopropanol (MIBK/IPA) mixture with a volume ratio of 1:3 for 40 s, followed by rinsing in IPA for 40 s. A 30-nm-thick chromium (Cr) layer was subsequently deposited by electron-beam evaporation at a deposition rate of 0.01 nm/s using a TF500 evaporator. The unexposed resist was then removed by acetone lift-off, leaving the Cr layer as a hard mask for subsequent etching. The exposed a-Si layer was etched by reactive ion etching (RIE) using Ar and $CHF_3$ as the process gases, with the Cr layer serving as the etch mask. After completion of the etching process, the Cr mask was removed by immersing the sample in a commercial chromium etchant for 3 min. This process yielded silicon bi-rods with bar lengths ranging from 550 to 700 nm, which were subsequently used to investigate the strong light-matter coupling behavior of the hybrid metasurface.

## Numerical simulations

We employ COMSOL Multiphysics to simulate the transmission spectra and near-field distributions of nanostructures. In our calculation process, we use periodic boundary conditions in the $x$ and $y$ directions, and a perfectly matched layer (PML) condition in the $z$ direction to prevent nonphysical reflections. The mesh of the whole simulation area is divided into 2 nm × 2 nm × 2 nm pixels to obtain accurate calculation results. We select a plane wave incident perpendicularly to the metasurface along the $z$ direction as the excitation source of light. The permittivity of ITO is measured experimentally by means of spectroscopic ellipsometry.

## Experiment Setup

*Harmonic generation measurements*

The output pulses from a femtosecond optical parametric amplifier (Opera-Solo, Light Conversion) were focused onto the sample using a lens, yielding a spot size of approximately 90 μm at the focal plane. The generated THG signal was collected in the forward direction and passed through a set of optical filters to isolate the third-harmonic emission. Specifically, a short-pass filter was employed to block residual fundamental and idler beams below 850 nm. The transmitted signal was subsequently collimated and refocused by a lens assembly, resulting in a beam spot of approximately 240 μm at the sample plane. A bandpass filter was then used to further suppress any spectral components other than the third-harmonic signal. The purified THG output was focused into a monochromator for spectral dispersion, and the signal was detected by a photomultiplier tube (PMT) coupled with a lock-in amplifier to extract the THG spectrum.

*Polarization-resolved ultrafast pump-probe spectroscopy*

The fundamental laser source, beam splitting (30:70), and temporal delay line remained identical to the standard pump-probe setup. The probe beam (normally incident) and the pump beam (incident at 18°, with power controlled by an ND filter) were spatially overlapped on the sample. The probe beam was focused onto the sample to a spot size of approximately 80 μm. The polarization state of the probe beam was controlled by a combination of a half-wave plate and a linear polarizer. The pump beam was focused to a spot size of approximately 440 μm. The pump beam was subsequently blocked, the transmitted FW was detected by a biased InGaAs photodetector (DET10N2, Thorlabs).

# Acknowledgements

We thank Ms. Junying Zhang from the Center for Alloy Innovation and Design (CAID) at Xi'an Jiaotong University for help with EBL fabrications, and Prof. Fu Liu for assistance with simulations. We also acknowledge support from the National Natural Science Foundation of China under Grant No. 12304371 and the Young Talent Support Plan of Xi’an Jiaotong University.

# Conflicts of Interest

There are no conflicts to declare.

# Data Availability Statement

The data that support the findings of this study are available from the corresponding author upon reasonable request.

# Supplemental document

See Supplement for supporting content.

# Supporting information for

# Ultrafast Anisotropic Optical Nonlinearity Enabled by a Strongly Coupled Dielectric Metasurface

Yingying Zhang, Jinhai Si, Xun Hou, Kuidong Wang*

*Key Laboratory for Physical Electronics and Devices of the Ministry of Education and Shaanxi Key Lab of Information Photonic Technique, School of Electronic Science and Engineering, Xi'an Jiaotong University, Xi'an, 710049, China*

Email: wangkuidong@xjtu.edu.cn

## S1. Analysis of dispersion of ENZ mode

The dispersion relation of the ENZ mode of the ITO layer used in this paper is obtained by solving Maxwell's equations of the three-layer system, as follows[1,2]:

$$1 + \frac{\epsilon_0 k_{z2}}{\epsilon_2 k_{z0}} = itan(k_{z1}d)(\frac{\epsilon_1 k_{z2}}{\epsilon_2 k_{z1}} + \frac{\epsilon_0 k_{z1}}{\epsilon_1 k_{z0}}), \tag{S1}$$

where $k_{zi}^2 = \epsilon_i \frac{\omega^2}{c^2} - k_{\parallel}^2$, $\epsilon_i$ represent the longitudinal wavenumber and the relative permittivity for free space (i=0), ITO layer(i=1), and glass substrate (i=2), respectively. $\omega$, d, $k_{\parallel}$ and c are the angular frequency, the thickness of the middle layer, the transverse wavenumber and the speed of light in vacuum, respectively. We bring in the permittivity of the ITO layer obtained by ellipsometry into the above equations. When the film thickness is much thinner than the skin depth of the ENZ material, such as the 33 nm ITO used in our study, the dispersion of the ENZ mode will be close to the ENZ frequency and stay nearly constant in a small wavenumber region. Since the dispersion of the ENZ mode lies on the right side of the air-light line, a hybrid structure that can support a wide range of wavevector components is required to efficiently excite the ENZ mode.

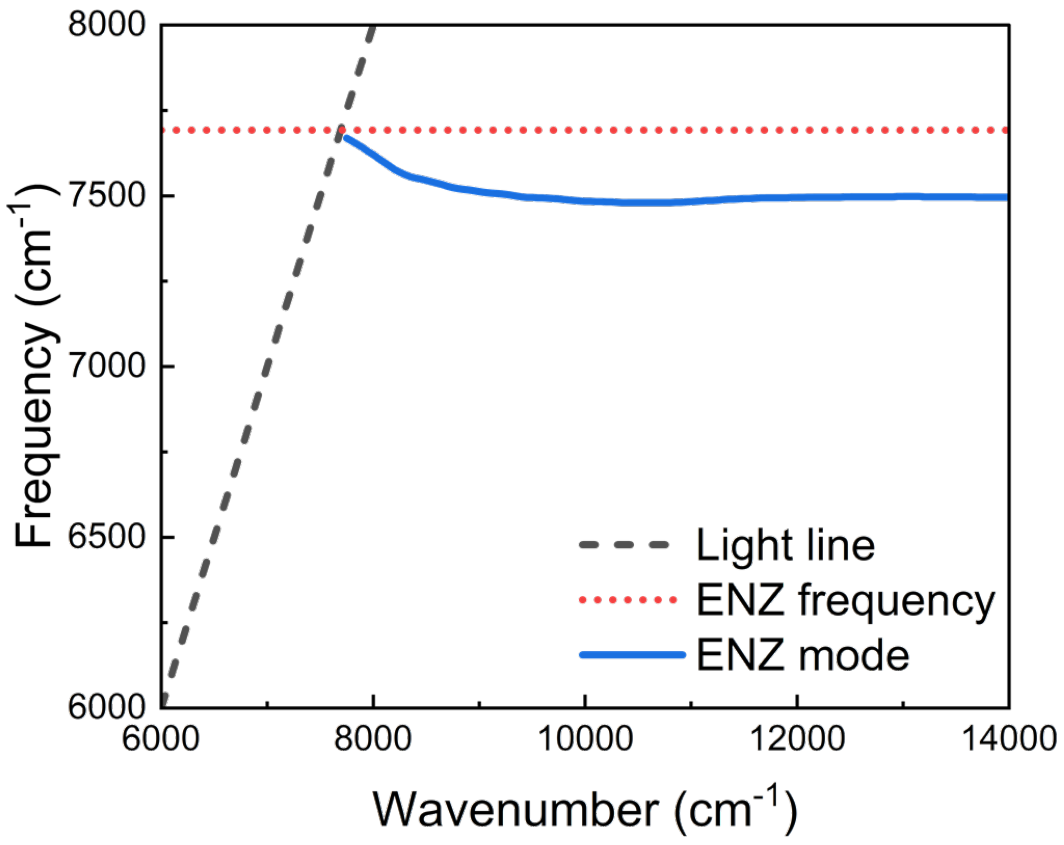

**Figure S1.** The dispersion relation of the ENZ mode (blue curve) in air/33 nm ITO/glass system. The black dashed line is the air-light line $\omega = c\ k_{\parallel}$, and the red dashed line denotes the ENZ frequency.

## S2. Multipole decomposition and near-field analysis of the q-BIC mode

The q-BIC mode can be confirmed by analyzing the Q factor of the optical mode in momentum space, as displayed in **Figure S2**(a). A pronounced enhancement of the Q factor is observed as the mode approaches the $\Gamma$ point, where the calculated Q factor reaches the order of $10^6$. As the mode moves away from the $\Gamma$ point, the symmetry protection is progressively relaxed, opening radiative decay channels and resulting in a rapid decrease of the Q factor. Such a divergence-like enhancement of Q near the $\Gamma$ point, together with its rapid reduction at finite in-plane momentum, is a characteristic signature of a symmetry-protected BIC[3].

We analyzed the far-field radiation of the q-BIC mode by the standard multipole decomposition method, and calculated the contributions from the electric dipole (ED,

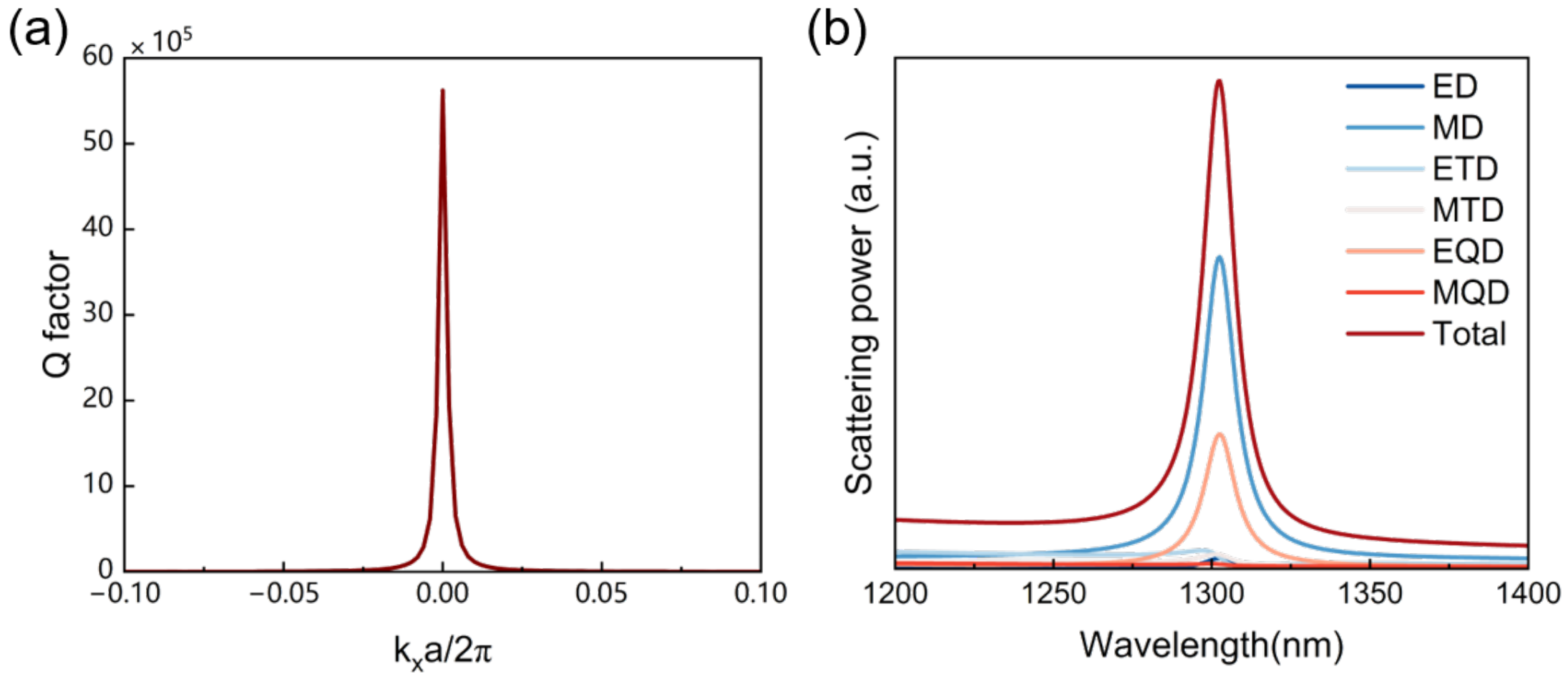

**Figure S2** (a) The Q factor as a function of the normalized wave vector, showing a peak near $k_x a/2\pi$ =0. (b) The scattering power of different multipole moments with gap perturbation $w_1$=195 nm.

$P_\alpha$), magnetic dipole (MD, $M_\alpha$), electric toroidal dipole (ETD, $T_\alpha^{(e)}$), magnetic toroidal dipole (MTD, $T_\alpha^{(m)}$), electric quadrupole (EQ, $Q_{\alpha\beta}^{(e)}$), and magnetic quadrupole (MQ, $Q_{\alpha\beta}^{(m)}$). In Cartesian coordinate system ($\alpha, \beta = x, y, z$), ED, MD, ETD, MTD, EQ, and MQ can be expressed as[4,5]

$$P_\alpha = \frac{1}{i\omega} \int \vec{j} d^3r \tag{S2}$$

$$M_\alpha = \frac{1}{2c} \int (\vec{r} \times \vec{j}) d^3r \tag{S3}$$

$$T_\alpha^{(e)} = \frac{1}{10c} \int [(\vec{r} \cdot \vec{j})\vec{r} - 2r^2\vec{j}] d^3r \tag{S4}$$

$$T_\alpha^{(m)} = \frac{k^2}{20} \int r^2 (\vec{r} \times \vec{j}) d^3r \tag{S5}$$

$$Q_{\alpha\beta}^{(e)} = \frac{1}{2i\omega} \int \left[ r_\alpha j_\beta + r_\beta j_\alpha - \frac{2}{3} (\vec{r} \cdot \vec{j}) \delta_{\alpha,\beta} \right] d^3r \tag{S6}$$

$$Q_{\alpha\beta}^{(m)} = \frac{1}{3c} \int \left[ (\vec{r} \times \vec{j})_\alpha r_\beta + (\vec{r} \times \vec{j})_\beta r_\alpha \right] d^3r \tag{S7}$$

$c, r, \omega, n, k, \vec{E}$ and $\vec{j} = i\omega(n^2 - 1)\vec{E}$ denote the speed of light, the location, the angular frequency of light, the refractive index, the wave vector, the electric field, and the current density, respectively. The scattering powers corresponding to each multipole moment contribution can be given as

$$I_P = \frac{2\omega^4}{3c^3} |P_\alpha|^2 \tag{S8}$$

$$I_M = \frac{2\omega^4}{3c^3} |M_\alpha|^2 \tag{S9}$$

$$I_{T^{(e)}} = \frac{2\omega^6}{3c^5} |T_\alpha^{(e)}|^2 \tag{S10}$$

$$I_{T^{(m)}} = \frac{2\omega^6}{3c^5} \left| T_\alpha^{(m)} \right|^2 \tag{S11}$$

$$I_{Q^{(e)}} = \frac{\omega^6}{5c^5} \sum |Q_{\alpha\beta}^{(e)}|^2 \tag{S12}$$

$$I_{Q^{(m)}} = \frac{\omega^6}{40c^5} \sum |Q_{\alpha\beta}^{(m)}|^2 \tag{S13}$$

As shown in **Figure S2**(b), the q-BIC mode is dominated by magnetic dipole and electric quadrupole components.

## S3. Numerical simulation of q-BIC mode in orthogonal polarization

For comparison with the strongly coupled sample, we simulated the transmission spectra of the uncoupled silicon nanorod dimer array under two orthogonal polarizations. Under *y*-polarized excitation, when the two nanorods have identical widths of 200 nm, an extremely narrow resonance emerges, corresponding to a symmetry-protected BIC (**Figure S3**(a)). Under otherwise identical conditions, no corresponding resonance is observed for *x*-polarized excitation (**Figure S3**(b)). This pronounced polarization dependence confirms that the BIC mode supported by the metasurface is intrinsically anisotropic.

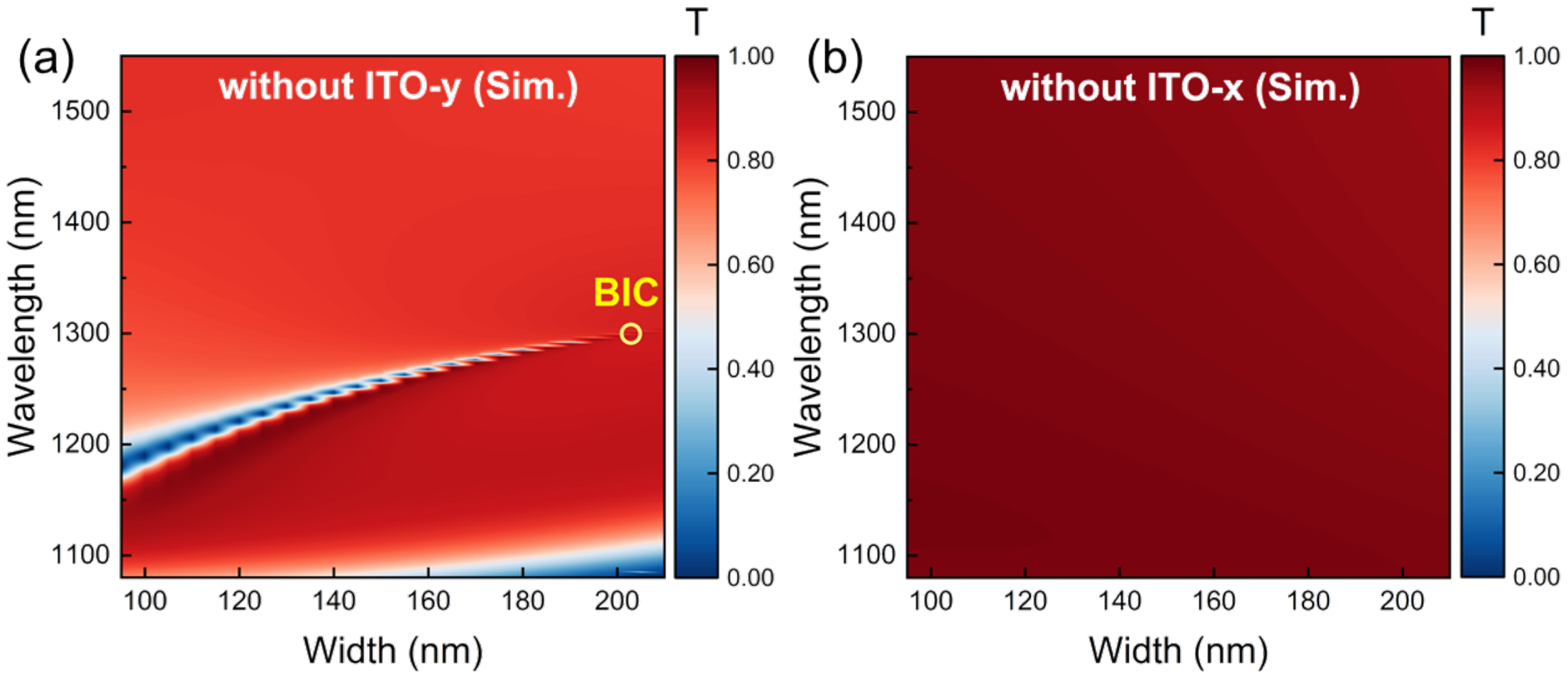

**Figure S3** (a) Transmission spectrum of the silicon nanorod dimer array without the ITO layer under *y*-polarized excitation. (b) Transmission spectrum of the silicon nanorod dimer array without the ITO layer under *x*-polarized excitation.

## S4. Coupled harmonic oscillator model

To investigate the hybridization between the quasi-bound state in the continuum (q-BIC) and the epsilon-near-zero (ENZ) mode, a two-mode coupled-oscillator model is employed. The resonance wavelengths of the two hybrid branches are first extracted from the transmission spectra at different structural widths $w_1$ and converted into energies using $E = hc/\lambda$. The effective Hamiltonian can be expressed as[6]:

$$\hbar \begin{pmatrix} \tilde{\omega}_Q & g \\ g & \tilde{\omega}_{ENZ} \end{pmatrix} \begin{pmatrix} \alpha \\ \beta \end{pmatrix} = E_{\pm} \begin{pmatrix} \alpha \\ \beta \end{pmatrix} \tag{S14}$$

where $\tilde{\omega}_Q = \omega_Q - i\gamma_Q$ and $\tilde{\omega}_{ENZ} = \omega_{ENZ} - i\gamma_{ENZ}$ represent the complex resonance frequency of the q-BIC and the ENZ mode, respectively. $\alpha$ and $\beta$ are the Hopfield coefficients, which satisfy $|\alpha|^2 + |\beta|^2 = 1$. By diagonalizing Eq. (S14), we can acquire the dispersion relationship of the polariton modes:

$$E_{\pm} = \frac{\hbar}{2}(\omega_Q + \omega_{ENZ} - i\gamma_Q - i\gamma_{ENZ}) \pm \left\{4g^2 + \left[\omega_Q - \omega_{ENZ} - i(\gamma_{ENZ} - \gamma_Q)\right]^2\right\}^{1/2} \tag{S15}$$

At zero detuning, i.e, $\omega_Q = \omega_{ENZ}$, the Rabi splitting of the coupling system can be calculated as

$$\hbar\Omega = 2\left[g^2 - \frac{1}{4}\left(\gamma_{ENZ} - \gamma_Q\right)^2\right]^{1/2} \tag{S16}$$

The relative contributions of the q-BIC and ENZ modes are obtained from the squared amplitudes of the normalized eigenvectors. For the upper polariton (UP) branch, these fractions are given by $f_{BIC}^{UP} = (1 + \Delta/\sqrt{\Delta^2 + 4g^2})/2$, and $f_{ENZ}^{UP} = 1 - f_{BIC}^{UP}$, where $\Delta = E_{BIC}(\omega) - E_{ENZ}$ is the detuning (**Figure 4**(a)). As the structural width increases, the q-BIC resonance redshifts and the detuning decreases. The two contributions become approximately equal at $w_1$=145 nm, indicating an approximately equal mixture of the two modes within the model. Meanwhile, the Rabi splitting is around 230 meV.

We analyzed the angle-dependent coupling behavior using a coupled-oscillator model to further investigate the origin of the coupled mode dispersion observed in **Fig. 2**(c). As shown in **Figure 4**(b), the inferred coupling strength initially increases from approximately 116 meV at normal incidence to 153 meV near 20°, followed by a gradual decrease at larger angles.

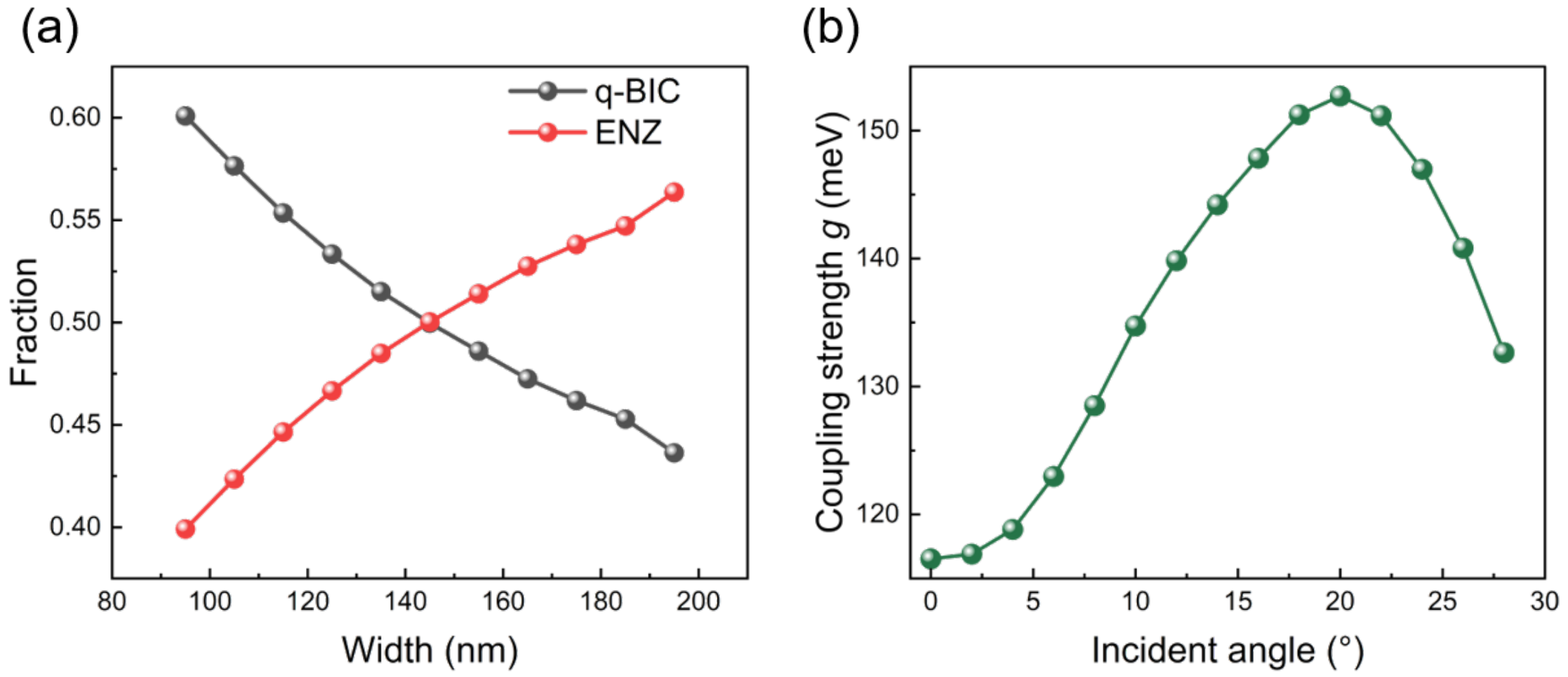

**Figure S4** (a) Relative contributions of the q-BIC (black) and ENZ (red) modes to the upper coupled branch. (b) Dependence of the coupling strength on the angle of incidence.

## S5. Angle-dependent harmonic generation

We compared the electric-field distributions under $y$-polarized excitation with and without the ITO layer. As shown in **Figure 5**(a), the introduction of the ITO layer leads to pronounced electric-field localization within the 33-nm-thick ITO layer at the upper polariton resonance, highlighting the crucial role of the ENZ material in facilitating strong coupling. We further investigated the angle-resolved harmonic responses of the strongly coupled sample under $y$-polarized excitation. As shown in **Figure 5**(b) and **Figure 5**(c), both THG and SHG intensities initially increase with increasing incidence angle, reach their respective maxima, and subsequently decrease at larger angles.

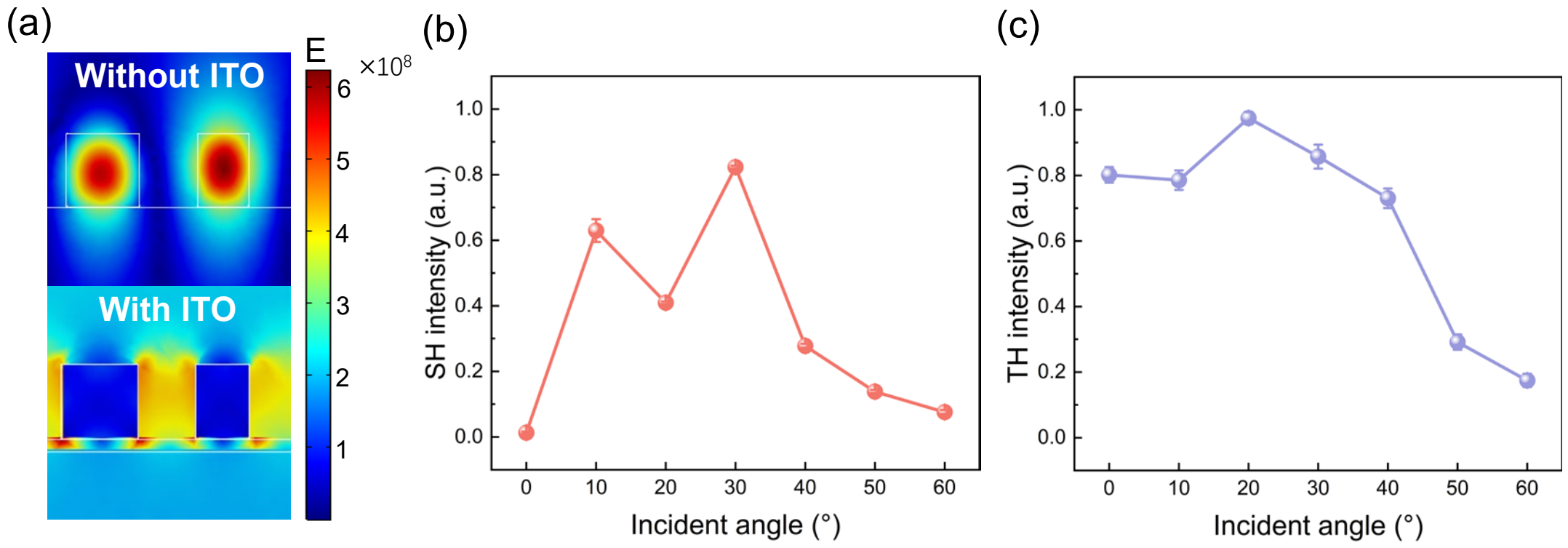

**Figure S5** (a) Electric-field distributions of the Si bi-rod array without the ITO layer at the q-BIC resonance and the strongly coupled sample with the ITO layer at the upper coupled resonance ($w_1$ = 140 nm). (b,c) Angle-resolved (b) SHG and (c) THG spectra of the strongly coupled sample under $y$-polarized excitation at an incident intensity of 40 GW $cm^{-2}$.

## S6. Temporal response of the strongly coupled system

We modeled the 33 nm ITO film and the 200 nm a-Si film as independent reference films on glass. Both films were initially at 300 K. We neglected spatial heat diffusion and interfacial heat transfer over the first few picoseconds. A common set of energy balance equations describes the electronic temperature $T_e$ and lattice temperature $T_l$ in each film:

$$\frac{dN}{dt} = -\gamma_{ee} N - \gamma_{ep} N + Q(t) \tag{S17}$$

$$C_e(T_e)\frac{dT_e}{dt} = -G(T_e - T_l) + \gamma_{ee} N \tag{S18}$$

$$C_l \frac{dT_l}{dt} = G(T_e - T_l) + \gamma_{ep} N \tag{S19}$$

Here, $N$ is the nonthermal electronic energy density, initially zero, and $Q(t)$ is the absorbed power per unit volume. The rates $\gamma_{ee}$ and $\gamma_{ep}$ describe energy transfer from nonthermal electrons to thermal electrons and the lattice, respectively. $C_e$ and $C_l$ are the corresponding volumetric electronic and lattice heat capacities, and $G$ is the electron-phonon coupling coefficient.

For direct carrier heating, we used the conventional two-temperature equations. The relaxation time of the temperature difference for constant heat capacities is given by:

$$\tau_{ep} = \frac{C_e C_l}{G(C_e + C_l)} \tag{S20}$$

We used a 50 fs Gaussian pump pulse (intensity FWHM) at 1140 nm and 6.0 mJ $cm^{-2}$. For ITO [7], we used $C_e = \gamma T_e$ with $\gamma$ = 3.77 J $m^{-3}$ $K^{-2}$, $\gamma_{ep} = G/C_e$, and the room-temperature damping energy of 0.092 eV. We assumed that $G$ varied inversely with $T_l$. For a-Si [8], we assumed direct heating by two-photon absorption. The source followed the squared pump intensity and included only the energy above the assumed 1.7 eV bandgap. An assumed absorptance of 1% gave a fixed pair density of $8.61 \times 10^{24}$ $m^{-3}$ and $C_e$ = 357 J $m^{-3}$ $K^{-1}$. We used $C_l$ values of $2.58 \times 10^6$ and $1.60 \times 10^6$ J $m^{-3}$ $K^{-1}$ for ITO and a-Si, respectively. The electronic temperatures fell to 1/e of their peak

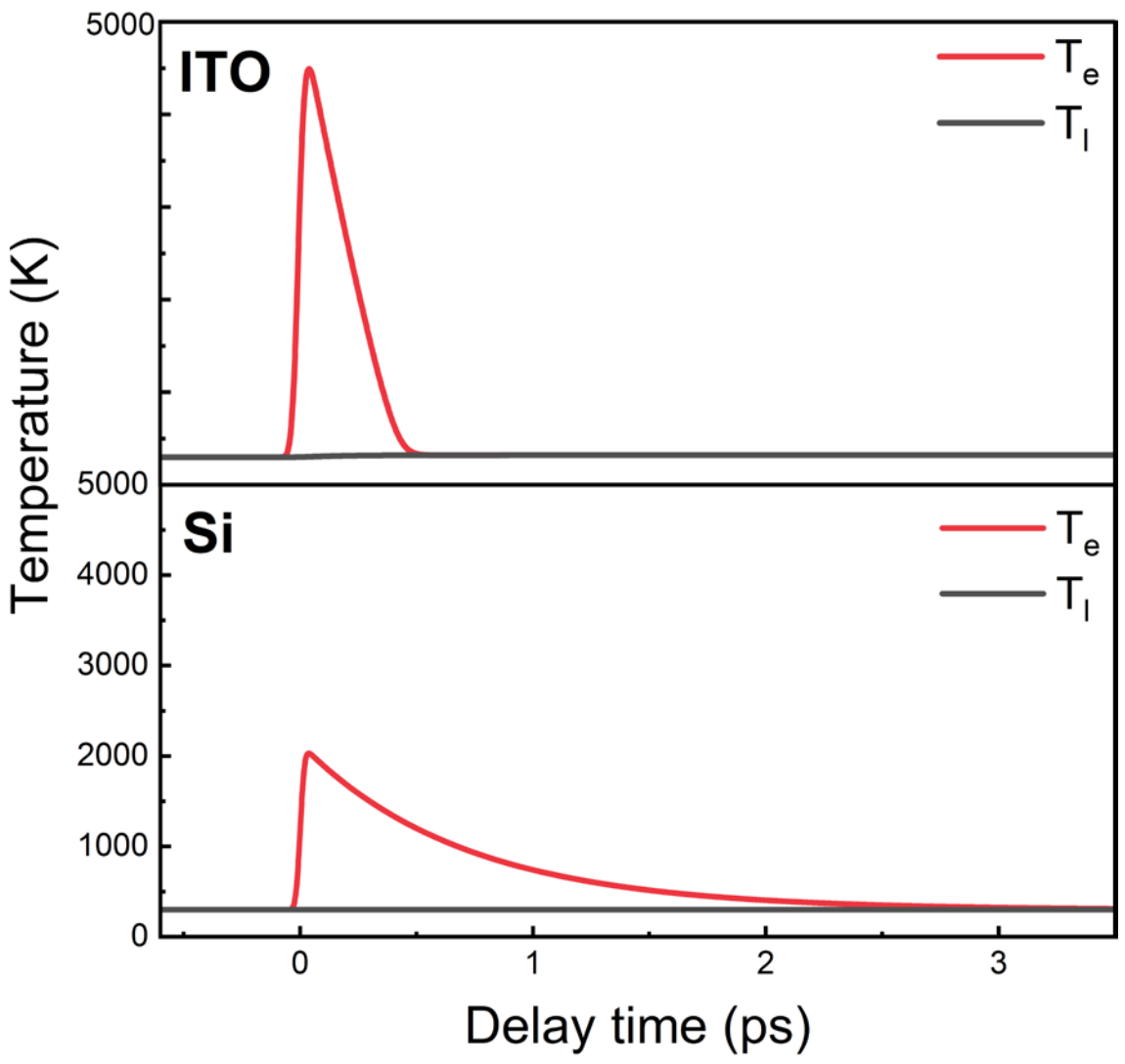

**Figure S6** Simulated ultrafast electron and lattice temperature dynamics in ITO and Si. Temporal evolution of the electron temperature ($T_e$, red) and lattice temperature ($T_l$, gray) in ITO (top panel) and Si (bottom panel) following femtosecond laser excitation.

excess above the final equilibrium temperature in 233 and 703 fs, respectively (**Figure S6**).